\documentclass[aps,prb,reprint,superscriptaddress,amsmath,amssymb,longbibliography,floatfix]{revtex4-2}

\usepackage{graphicx}
\usepackage{siunitx}
\usepackage[T1]{fontenc}
\usepackage[utf8]{inputenc}
\usepackage{hyperref}
\hypersetup{colorlinks=true,citecolor=blue,linkcolor=blue,urlcolor=blue}
\usepackage{upgreek}

\newcommand{\Xline}{\mathrm{X}}
\newcommand{\XXline}{2\mathrm{X}}
\newcommand{\XXXline}{3\mathrm{X}}

\def \FUW{Faculty of Physics, University of Warsaw, 02-093 Warsaw, Poland}
\def \LNCMI{Laboratoire National des Champs Magn\'etiques Intenses, CNRS-UGA-UPS-INSA-EMFL, 38042 Grenoble, France}
\def \Centera{CENTERA, CEZAMAT, Warsaw University of Technology, 02-822 Warsaw, Poland}

\begin{document}
 
\title{Contrasting orbital and Zeeman responses of $s$- and $p$-shell excitonic transitions\\ in a single GaAlAs quantum dot}

\author{Maciej R. Molas}
\email{maciej.molas@fuw.edu.pl}
\affiliation{\FUW}
\affiliation{\LNCMI} 
\author{Aurelien A. L. Nicolet}
\affiliation{\LNCMI}
\author{Marek Potemski}
\affiliation{\FUW}
\affiliation{\LNCMI}
\affiliation{\Centera}
\author{Adam Babi\'nski}
\affiliation{\FUW}

\begin{abstract}
We investigate the high-field magneto-optical response of two neutral excitonic emission lines in a single GaAlAs/AlAs quantum dot (QD): the exciton ($\Xline$) line, originating from the ground $s$ shell, and the triexciton ($\XXXline$) line, involving emission from the $p$ shell.
Microphotoluminescence measured in the Faraday geometry up to 19~T reveals markedly different orbital and Zeeman responses of these two excitonic emissions.
The mean energy of the $\Xline$ line increases monotonically with field, whereas the $\XXXline$ line initially redshifts, reaches a minimum near 14~T, and then turns upward.
A simultaneous fit within a modified Fock-Darwin framework describes both dispersions with a common confinement energy $\hbar\omega_0\approx19.7$~meV, an effective reduced mass $\mu^\ast\approx0.084m_0$, and an effective coupling of approximately 5.7~meV between the $p$-shell triexciton configurations.
The Zeeman splitting is approximately three times larger for $\XXXline$ than for $\Xline$ at low fields; at higher fields the $\Xline$ splitting becomes superlinear, whereas the $\XXXline$ splitting becomes sublinear. 
These results reveal a common effective orbital confinement scale and a pronounced shell dependence of the Zeeman response, consistent with different magnetic-field-induced modifications of the valence-band states associated with the $s$ and $p$ shells in a QD.
\end{abstract}

\maketitle

\section{Introduction \label{sec:Intro}}
Semiconductor quantum dots (QDs) provide a solid-state realization of an artificial atom in which charge carriers occupy discrete, shell-like states and form few-particle excitonic complexes~\cite{Bayer1998,bayernature,hawrylak}. 
In the simplest description, lateral confinement is approximated by a two-dimensional isotropic harmonic potential. 
When a magnetic field is applied perpendicular to the QD plane, the single-particle orbital energies evolve according to the Fock-Darwin (FD) spectrum ~\cite{Fock1928,Darwin1931}. 
When extended to include Coulomb interactions and correlations among the confined carriers, this model has been highly successful in describing the magnetic-field evolution of multiexcitonic states in strongly confined QDs.
In particular, it accounts for the evolution of emission lines associated with the s, p, and d shells, as resolved by magneto-photoluminescence (magneto-PL) spectroscopy~\cite{Raymond2004,babinskiprb2006b}. 
In real QDs, however, deviations from the ideal FD picture may arise from, $e.g.$, confinement anisotropy and valence-band mixing~\cite{Bester2005,Korkusinski2009}.

Magnetic-field spectroscopy offers two complementary views of confined excitonic states. 
The mean energy of the two circularly polarized components probes predominantly the orbital response, with the leading Zeeman contribution removed by averaging. 
In the low-field perturbative limit, the ground-state exciton exhibits the familiar quadratic diamagnetic shift, whose magnitude is directly related to the lateral extent of the electron-hole ($e$-$h$) wave function~\cite{Bayer1998Dia,Walck1998}. 
At sufficiently high magnetic fields, the magnetic length becomes comparable to the characteristic lateral confinement length and the dispersion crosses over toward a Landau-like regime~\cite{Paskov2000,Babinski2006HighField}. 
The energy difference between the $\sigma^{+}$ and $\sigma^{-}$ components probes the Zeeman response, which is particularly sensitive to the valence-band composition of the hole state. A constant effective Land\'e factor is often adequate at low fields, whereas nonlinear Zeeman splittings can arise when heavy-hole (HH) and light-hole (LH) states are mixed and their admixture evolves with magnetic field~\cite{Rinaldi1996,Climente2005,Blokland2007,Jovanov2012,Tholen2019,Moratis2021,Schimpf2025}.

\begin{figure*}[t]
    \centering
    \includegraphics[width=0.8\linewidth]{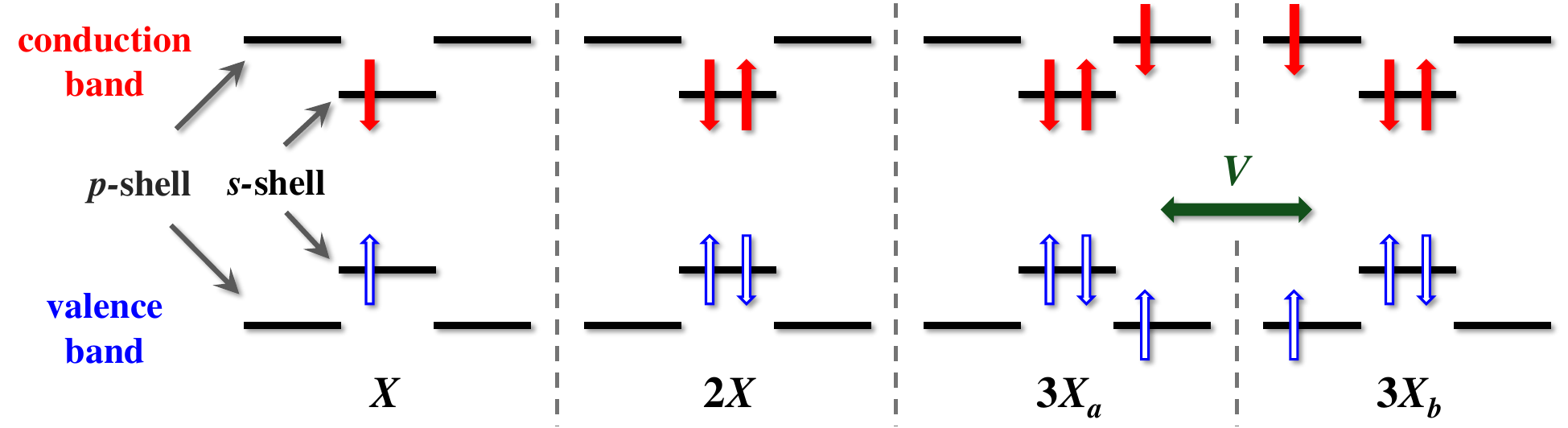}
    \caption{ Schematic representation of the single-particle shell occupations in the neutral exciton ($X$), biexciton ($2X$), and two representative
    triexciton configurations ($3X_a$ and $3X_b$).
    Red solid and blue open arrows represent electrons and holes, respectively.
    While the $s$ shell is completely filled in the biexciton and triexciton states, the additional electron-hole pair in the triexciton occupies the $p$ shell.
    The green double-headed arrow indicates the Coulomb coupling $V$ between the two triexciton configurations.
}
\label{fig:configurations}
\end{figure*}

The distinction between many-particle states and the optical lines emitted upon their recombination is important in what follows.
Throughout this work, italic symbols $X$, $2X$, and $3X$ denote neutral excitonic states containing one, two, and three $e$-$h$ pairs, respectively, while the corresponding emission lines are denoted by roman symbols $\Xline$, $\XXline$, and $\XXXline$.
In particular, $\Xline$ and $\XXXline$ refer to the $X\rightarrow0$ and $3X\rightarrow2X$ transitions, respectively.

Within the cylindrically symmetric confinement model, the single-particle states of the $s$ and $p$ shells are characterized by the envelope orbital angular momentum quantum numbers $m=0$ and $m=\pm1$, respectively.
Because the lowest $s$ shell can accommodate two electrons and two holes with opposite spin projections, it is completely filled in the $2X$ ground state.
As schematically illustrated in Fig.~\ref{fig:configurations}, both the $X$ and $2X$ ground-state configurations have zero total envelope angular momentum, whereas the additional $e$-$h$ pair in the $3X$ ground-state configuration occupies the  $p$ shell~\cite{hawrylak,bayernature,Molas2016Quad}.
Accordingly, the $X\rightarrow0$ and $2X\rightarrow X$ transitions involve recombination within the $s$ shell, while the $3X\rightarrow2X$ transition involves recombination within the $p$ shell.
We note that the $3X$ state can also decay radiatively via recombination of an $e$-$h$ pair within the $s$ shell, leaving the QD in an excited biexciton state ($2X^{*}$) with one $e$-$h$ pair in each of the $s$ and $p$ shells~\cite{Schmidgall2014}.
Here, we focus exclusively on the $3X\rightarrow2X$ transition associated with the $p$-shell recombination.

Unlike the ground-state exciton, the triexciton exhibits additional orbital degrees of freedom associated with the $p$-shell carriers, giving rise to several many-particle configurations, two of which are schematically illustrated in Fig.~\ref{fig:configurations}.
In the cylindrically symmetric limit, the two configurations shown in Fig.~\ref{fig:configurations} involve opposite combinations of the electron and
hole envelope orbital angular momenta, while preserving zero total envelope angular momentum.
Coulomb interactions between carriers and confinement anisotropy can couple these configurations, modifying both their energies and optical properties~\cite{babinskiprb2006b, chithraniE,Korkusinski2009}.
An external magnetic field provides an additional means of controlling their relative energies and degree of mixing.
The $\XXXline$ emission therefore provides a sensitive optical probe of the orbital properties of the $p$-shell carriers in the presence of a filled $s$ shell and the associated Coulomb interactions.

The fine structure of the $\XXXline$ emission and its relation to the anisotropy of the confinement potential have been investigated in both InAs/GaAs~\cite{babinskiprb2006b} and GaAlAs/AlAs QDs~\cite{molastri,Molas2016Quad}. 
In GaAlAs/AlAs QDs, polarization-resolved and photon-correlation measurements established the neutral multiexciton radiative cascade and revealed a substantially larger fine-structure splitting of $\XXXline$ than of $\Xline$~\cite{Molas2016Quad}. Together with previous studies of excitonic states and their magnetic-field evolution in this QD system~\cite{molasnatural,pietkaprb,Molas2014MagneticField,molascharged,Molas2016Triplet,Molas2016PRB}, these results provide a basis for a same-dot comparison of the magneto-optical responses associated with the $s$ and $p$ shells.

Here we present a unified analysis of the magnetic-field evolution of the $\Xline$ and $\XXXline$ emission lines from a single GaAlAs/AlAs QD. 
We show that their mean transition energies can be described quantitatively within a common modified FD framework using a shared confinement energy and effective reduced mass, despite their qualitatively different field dispersions.
In contrast, their Zeeman splittings display opposite nonlinearities, pointing to a strongly shell-dependent magnetic response of the valence-band states. 
The combined analysis therefore separates a largely common orbital confinement scale from a shell-dependent Zeeman response associated with valence-band mixing.

\section{Experimental methods \label{sec:procedure}}
\subsection{Sample}

The active part of the structure investigated in this work was intentionally designed as a type-II GaAs/AlAs bilayer, consisting of a $d_{\mathrm{GaAs}}=2.4$~nm GaAs layer and a $d_{\mathrm{AlAs}}=10$~nm AlAs layer, embedded between wide $\mathrm{Ga}_{0.67}\mathrm{Al}_{0.33}\mathrm{As}$ barriers~\cite{truby,wysmolekappa}.
Previous studies of the same structure demonstrated that the bilayer is not laterally uniform~\cite{wysmolekE,wysmolekappa}.
Growth-induced Ga-rich inclusions are formed locally, replacing the nominal GaAs/AlAs bilayer by islands of
$\mathrm{Ga}_{1-x}\mathrm{Al}_{x}\mathrm{As}$ with $x<0.33$.
These inclusions act as relatively strongly confined semiconductor QDs.

The QDs are characterized by a remarkably low areal density of approximately $10^{5}$-$10^{6}$~cm$^{-2}$, which allows individual emitters to be addressed without additional nanofabrication.
Their emission is distributed over a broad energy range of approximately 1.56-1.68~eV~\cite{wysmolekappa, molasnatural, martin, molascharged, pietkaprb, MolasPhD2014}.
The broad distribution of emission energies reflects variations in both the lateral extent of the confining potential and the Al content of individual Ga-rich inclusions.
Despite these variations, the single-dot spectra exhibit a reproducible shell-like structure, with emission associated with the  $s$ and $p$ shells.

\subsection{Magneto-photoluminescence}
Single-dot micro-photoluminescence ($\upmu$-PL) measurements were performed at $T=4.2$~K.
The QDs were excited quasi-resonantly using a continuous-wave tunable Ti:sapphire laser operating at $\lambda=725$~nm
($E_{\mathrm{exc}}\simeq1.71$~eV).
Under these conditions, photocarriers are created predominantly in the QDs, favoring capture of complete excitons and reducing the contribution of carrier capture from the surrounding bilayer~\cite{pietkaprb}.

Magneto-$\upmu$-PL measurements were carried out in the Faraday geometry, with the magnetic field applied along the growth direction of the structure.
The high-field measurements were performed in magnetic fields up to 19~T using a resistive magnet.
The sample was mounted on an $x$-$y$-$z$ piezoelectric positioning stage and kept at liquid-helium temperature in a bath cryostat.
Optical access was provided by a Y-shaped single-mode fiber equipped with a microscope objective, producing an excitation spot area of approximately 1~$\upmu$m$^2$ on the sample surface~\cite{adamphysE}.
The excitation laser was coupled into one branch of the Y-shaped fiber and focused onto the selected QD by the microscope objective.
The emitted PL was collected by the same objective and guided through the second branch of the fiber to a 0.5-m monochromator equipped with
a liquid-nitrogen-cooled charge-coupled-device (CCD) detector.
The assignment of the $\sigma^{+}$ and $\sigma^{-}$ components was based on previous measurements of the same experimental system~\cite{MolasPhD2014}.
The peak energies of the two polarization components were extracted by fitting the corresponding emission lines at each magnetic field.
The mean transition energies and Zeeman splittings were subsequently calculated from the extracted peak positions.

\begin{figure}[t]
    \centering
    \includegraphics[width=1\columnwidth]{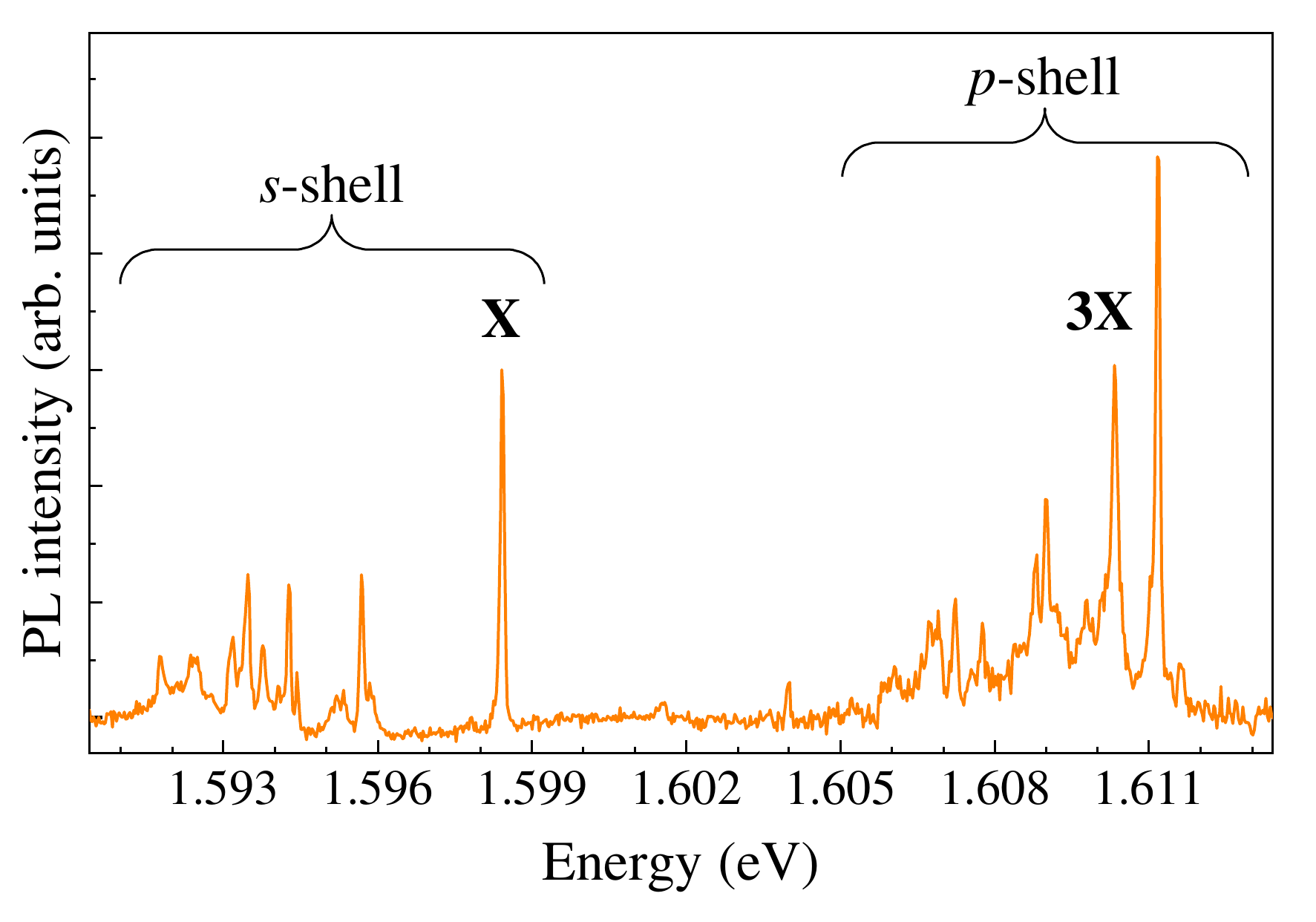}
    \caption{Zero-field micro-photoluminescence spectrum of the single GaAlAs/AlAs QD investigated in this work, measured at $T=4.2$~K under quasi-resonant excitation ($E_{\mathrm{exc}}\simeq1.71$~eV).
    The lower- and higher-energy groups of emission lines are associated with recombination involving the $s$- and $p$-shell states, respectively.
    The $\Xline$ and $\XXXline$ emission lines analyzed in this work are indicated.
}
    \label{fig:pl}
\end{figure}

\section{Results and analysis}
\subsection{Zero-field spectrum and magnetic-field evolution}

Figure~\ref{fig:pl} presents the zero-field micro-PL spectrum of the single GaAlAs/AlAs QD investigated in this work.
Two distinct groups of emission lines can be identified.
The lower-energy group, extending approximately from 1.591 to 1.599~eV, is associated with recombination involving carriers occupying the $s$ shell, whereas the higher-energy group above approximately 1.605~eV originates predominantly from excitonic configurations involving the $p$ shell.
The shell-like structure of the emission spectrum is a characteristic feature of strongly confined QDs~\cite{Raymond2004,Babinski2006HighField,Molas2016PRB,Molas2016Quad}.

\begin{figure}[t]
    \centering
    \includegraphics[width=\columnwidth]{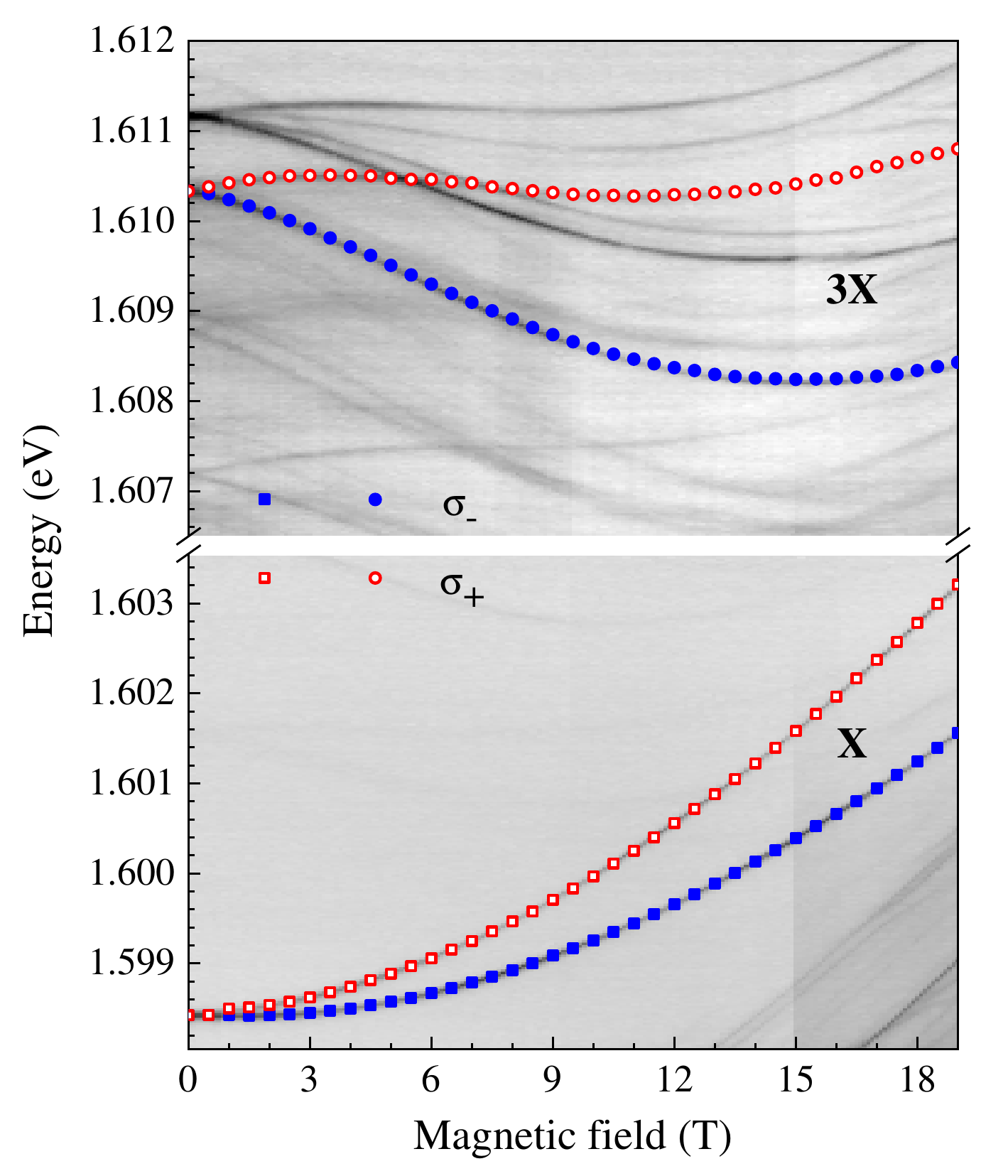}
    \caption{
    Magnetic-field evolution of the $\Xline$ and $\XXXline$ emission lines of the single GaAlAs/AlAs QD shown in Fig.~\ref{fig:pl}.
    The gray-scale map shows the magneto-PL intensity measured in the Faraday geometry at $T=4.2$~K.
    The extracted peak energies of the $\sigma^{+}$ and $\sigma^{-}$ components are superimposed: red open symbols correspond to $\sigma^{+}$ polarization and blue solid symbols to $\sigma^{-}$ polarization.
    Squares and circles denote the $\Xline$ and $\XXXline$ emission lines, respectively.
    The break in the vertical energy axis separates the spectral regions of the $s$- and $p$-shell transitions. 
    }
    \label{fig:magnetoPL}
\end{figure}

Among the $s$-shell emissions, the prominent line at around 1.598~eV is identified as the neutral exciton ($\Xline$), corresponding to $X\rightarrow0$ recombination within the ground $s$ shell, whereas the higher-energy line near 1.610~eV is attributed to the neutral triexciton ($\XXXline$), arising from $3X\rightarrow2X$ recombination of an $e$-$h$ pair occupying the $p$ shell and leaving behind the closed-shell biexciton state.
The assignment of these emission lines is supported by previous excitation-power, polarization-resolved, and photon-correlation measurements performed on the same family of GaAlAs/AlAs QDs~\cite{molasnatural,Molas2016Quad}.
Together, these two emission lines provide complementary insight into the magnetic response of the $s$ and $p$ shells of the same QD.

Having identified the $\Xline$ and $\XXXline$ emission lines, we now consider their evolution in an external magnetic field. 
Figure~\ref{fig:magnetoPL} shows the magneto-PL spectra measured in the Faraday geometry up to 19~T, together with the energies extracted for the $\sigma^{+}$ and $\sigma^{-}$ components of both emission lines.
The magnetic field induces a Zeeman splitting of the emission lines and simultaneously modifies their mean transition energies.
Both effects are strongly shell dependent.

For the $\Xline$ line, both circular components shift monotonically toward higher energies with increasing magnetic field.
Their mean energy exhibits the characteristic positive orbital shift expected for an excitonic state confined in the ground $s$ shell, while the separation between the $\sigma^{+}$ and $\sigma^{-}$ components progressively increases
with field.
The evolution of the $\XXXline$ line is qualitatively different. 
Its $\sigma^{+}$ and $\sigma^{-}$ components display a pronounced nonmonotonic field dependence: the lower-energy branch initially shifts to lower energy, reaches a minimum at intermediate fields, and turns upward again at higher
fields.
At the same time, the separation between the two components of the $\XXXline$ line is substantially larger than for $\Xline$.

\begin{figure}[t]
    \centering
    \includegraphics[width=\columnwidth]{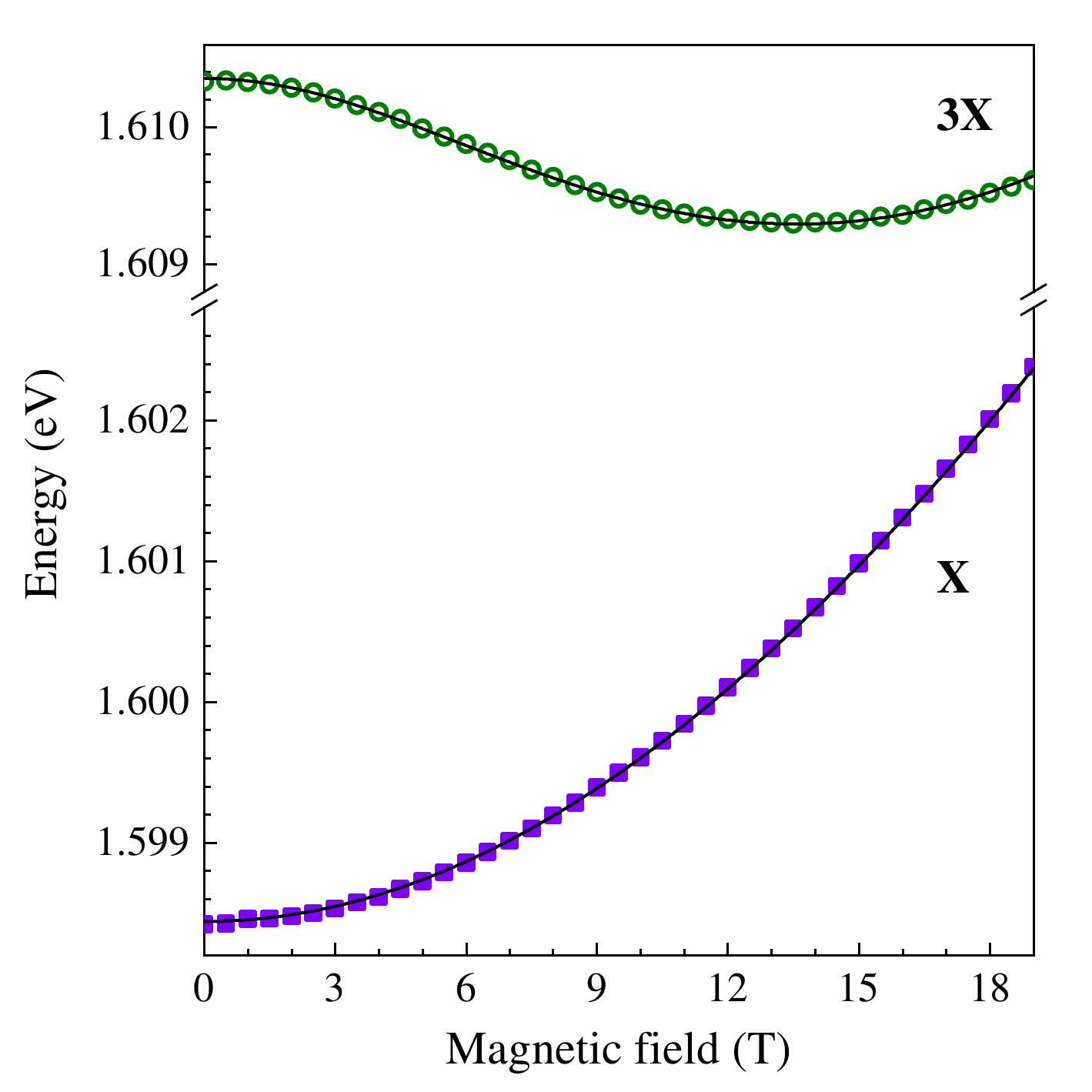}
    \caption{ Magnetic-field dependence of the mean transition energies of the $\Xline$ (squares) and $\XXXline$ (circles) emission lines, defined as $E_{\mathrm{av}}=[E_{\sigma^{+}}+E_{\sigma^{-}}]/2$.
    The two emission lines display qualitatively different orbital responses: the $\Xline$ energy increases monotonically with magnetic field, whereas the $\XXXline$ line initially shifts to lower energy, reaches a minimum near 14~T, and subsequently turns upward.
    The solid black curves represent a simultaneous fit of both data sets using the modified excitonic FD model described in the text.
    The same confinement energy $\hbar\omega_0$ and effective reduced mass $\mu^\ast$ are used for both emission lines.
}
\label{fig:orbital}
\end{figure}

\subsection{Orbital response and coupling of triexciton configurations}
To separate the orbital and Zeeman contributions to the magnetic-field evolution of the optical transitions, we consider the mean energy of the $\sigma^{+}$ and $\sigma^{-}$ components, $E_{\mathrm{av}}(B) = [{E_{\sigma^{+}}(B)+E_{\sigma^{-}}(B)}]/{2}$.
The resulting field dependences for the $\Xline$ and $\XXXline$ emission lines are shown in Fig.~\ref{fig:orbital}.
The two emission lines exhibit qualitatively different behavior.
The energy of the $\Xline$ line increases monotonically with magnetic field, as expected for an excitonic state involving the ground $s$ shell owing to the conventional diamagnetic shift~\cite{Bayer1998Dia,Molas2014MagneticField}.
In contrast, the $\XXXline$ line initially shifts toward lower energy, reaches a minimum at approximately 14~T, and turns upward at higher fields.

To describe these markedly different dispersions within a common framework, we employ a modified excitonic FD model~\cite{Fock1928,Darwin1931,Reuter2005,babinskiprb2006b}. 
For a two-dimensional parabolic confinement potential, the orbital states are described by
\begin{equation}
E_{n,m}(B) = (2n+|m|+1)\hbar\Omega(B) - \frac{m}{2}\hbar\omega_c, \label{eq:FD}
\end{equation}
where
\begin{equation}
\Omega(B) = \sqrt{\omega_0^2+\frac{\omega_c^2}{4}}, \qquad \omega_c = \frac{eB}{\mu^\ast}.
\label{eq:FDomega}
\end{equation}
Here, $n$ and $m$ denote the radial and envelope orbital angular momentum quantum numbers, respectively, $\hbar\omega_0$ is the characteristic
lateral confinement energy, and $\mu^\ast$ is an effective mass parameter.
Rather than treating the electron and hole Fock-Darwin spectra independently, we adopt a phenomenological excitonic description in which
their combined orbital response is parameterized by a common confinement energy and an effective reduced mass $\mu^\ast$.
The resulting parameters should therefore not be directly identified with the corresponding single-particle quantities.

For the $X\rightarrow0$ transition, which involves recombination within the ground $s$ shell, the absolute transition energy is written as
\begin{equation}
E_{\Xline}(B) = E_g + \sqrt{(\hbar\omega_0)^2 + \left( \frac{\hbar\omega_c}{2} \right)^2 },
\label{eq:FDX}
\end{equation}
where $E_g$ denotes an effective reference energy that incorporates the underlying band gap, vertical confinement, and field-independent
interaction contributions~\cite{babinskiprb2006b}.

The $\XXXline$ emission, corresponding to the $3X\rightarrow2X$ transition, involves a many-particle state consisting of a completely filled $s$ shell and an additional $e$-$h$ pair occupying the $p$ shell.

The orbital degrees of freedom of the $p$-shell carriers give rise to several triexciton configurations.
As schematically illustrated in Fig.~\ref{fig:configurations}, these configurations can be coupled by Coulomb interactions between electrons and holes, leading to the formation of optically active and inactive many-particle states even in a cylindrically symmetric confinement potential~\cite{chithraniE,Korkusinski2009}.
Confinement anisotropy can further modify their energies, mixing, and oscillator strengths.

To describe the magnetic-field evolution of the $\XXXline$ emission, we restrict the orbital part of the model to two effective configurations,
$|a\rangle$ and $|b\rangle$, motivated by the triexciton configurations $3X_a$ and $3X_b$ illustrated in Fig.~\ref{fig:configurations}.
These effective configurations are assumed to possess opposite orbital magnetic moments.

Within the reduced excitonic FD description, their field-dependent energies are represented by 
\begin{equation}
E_{a,b}(B)=E_g+\Delta_C+2\hbar\Omega(B)
\mp\frac{\hbar\omega_c}{2},
\end{equation}
where $\Delta_C$ accounts for the difference in many-particle interaction energies between the $X\rightarrow0$ and $3X\rightarrow2X$ transitions.
The orbital magnetic moments of the two configurations are parameterized by the same effective cyclotron frequency as that entering
the magnetic-confinement term.

Introducing a field-independent effective coupling $V_{\mathrm{mix}}$ between these configurations, the effective Hamiltonian for the orbital
contribution to the $3X\rightarrow2X$ transition, referenced to the final biexciton state, takes the form
\begin{equation}
H_{3X}^{\mathrm{opt}}(B)=
\begin{pmatrix}
E_a(B) & V_{\mathrm{mix}}\\
V_{\mathrm{mix}}^* & E_b(B)
\end{pmatrix}.
\label{eq:3X_hamiltonian}
\end{equation}

Diagonalization of the Hamiltonian yields two orbital branches:
\begin{equation}
E_{\XXXline}^{(\pm)}(B)=E_g+\Delta_C+2\hbar\Omega(B)
\pm\sqrt{|V_{\mathrm{mix}}|^2+
\left(\frac{\hbar\omega_c}{2}\right)^2}.
\label{eq:3X_branches}
\end{equation}

Assuming that the observed $\XXXline$ emission originates predominantly from the lower-energy branch, its mean transition energy can be expressed as
\begin{equation}
\begin{split}
E_{\XXXline}(B)={}&E_g+\Delta_C+2\sqrt{(\hbar\omega_0)^2+\left(\frac{\hbar\omega_c}{2}\right)^2}\\
&-\frac{1}{2} \sqrt{(\delta_p^{\mathrm{eff}})^2+ (\hbar\omega_c)^2},
\end{split}
\label{eq:FD3X}
\end{equation}
where $\delta_p^{\mathrm{eff}}=2|V_{\mathrm{mix}}|$ denotes the effective zero-field splitting of the coupled orbital configurations.

The coupling parameter $V_{\mathrm{mix}}$ effectively accounts for configuration-dependent Coulomb interactions and confinement anisotropy.
The corresponding energy scale $\delta_p^{\mathrm{eff}}$ should be distinguished from the fine-structure splitting of the optically
active triexciton states originating from the anisotropic $e$-$h$ exchange interaction.

Since the measured photon energy corresponds to the many-particle energy difference $E(3X)-E(2X)$, both $\Delta_C$ and $\delta_p^{\mathrm{eff}}$ should be regarded as effective transition-energy parameters rather than bare single-particle quantities.

A simultaneous fit of Eqs.~(\ref{eq:FDX}) and~(\ref{eq:FD3X}) to the experimental data is shown by the solid curves in Fig.~\ref{fig:orbital}. 
The reference energy $E_g$, confinement energy $\hbar\omega_0$, and effective reduced mass $\mu^\ast$ were constrained to be common to both emission lines. 
The fit yields
\begin{equation*}
E_g=1.57871\pm0.00012~\mathrm{eV},
\end{equation*}
\begin{equation*}
\hbar\omega_0 = 19.74\pm0.12~\mathrm{meV},
\qquad
\mu^\ast = (0.08426\pm0.00022)m_0,
\end{equation*}
together with
\begin{equation*}
\delta_p^{\mathrm{eff}} = 11.34\pm0.11~\mathrm{meV}, 
\qquad
\Delta_C = -2.156\pm0.069~\mathrm{meV}.
\end{equation*}
The obtained effective zero-field splitting corresponds to a configuration coupling strength of
\begin{equation*}
|V_{\mathrm{mix}}|=5.670\pm0.055~\mathrm{meV}.
\end{equation*}

The same parameter set reproduces both the monotonic increase of the $\Xline$ energy and the nonmonotonic evolution of the $\XXXline$ line.
The obtained confinement energy is comparable to characteristic confinement energies reported for strongly confined III-V QDs
~\cite{Reuter2005,babinskiprb2006b}.
The relatively large value of $\mu^\ast$ is qualitatively consistent with the confinement-induced enhancement of the exciton reduced mass reported
for narrow GaAs/AlGaAs quantum wells~\cite{Haldar2017}.
However, a direct quantitative comparison should
be made with caution because $\mu^\ast$ represents
an effective parameter of the present model.
The successful simultaneous description of the $\Xline$ and $\XXXline$ dispersions using common values of $\hbar\omega_0$ and $\mu^\ast$ indicates that both emission lines probe the same underlying lateral confinement potential, whereas their contrasting field dependences originate from the different orbital character of the $s$- and $p$-shell configurations.
The corresponding low-field diamagnetic coefficient of the $\Xline$ emission, obtained by expanding Eq.~(\ref{eq:FDX}) to second order in $B$, is
$\gamma_{\Xline}=
\frac{(\hbar e)^2}{8(\mu^\ast)^2\hbar\omega_0}
\approx12~\mu\mathrm{eV/T^2}$.
The negative low-field shift of the $\XXXline$ emission does not imply a negative conventional diamagnetic contribution.
Instead, within the present model, the nonmonotonic dispersion results from the competition between the positive magnetic-confinement term,
$2\hbar\Omega(B)$, and the negative orbital contribution, $-\sqrt{|V_{\mathrm{mix}}|^2+(\hbar\omega_c/2)^2}$,
associated with the coupled triexciton configurations.
At low magnetic fields, the latter contribution determines the negative curvature of the transition energy, whereas at sufficiently high fields the
magnetic-confinement term dominates, resulting in a blueshift.

The magnetic field at which the $\XXXline$ transition energy reaches its minimum can be obtained analytically from the condition
$\mathrm{d}E_{\XXXline}/\mathrm{d}B=0$, yielding
\begin{equation}
B_{\min}=
\frac{2\mu^\ast}{\sqrt{3}\hbar e}
\sqrt{(\hbar\omega_0)^2-
(\delta_p^{\mathrm{eff}})^2},
\label{eq:Bmin}
\end{equation}
provided that $\delta_p^{\mathrm{eff}}<\hbar\omega_0$. 
Using the fitted parameters, we obtain $B_{\min}\approx13.6$~T, in agreement with the experimentally observed minimum.

\begin{figure}[t]
    \centering
    \includegraphics[width=\columnwidth]{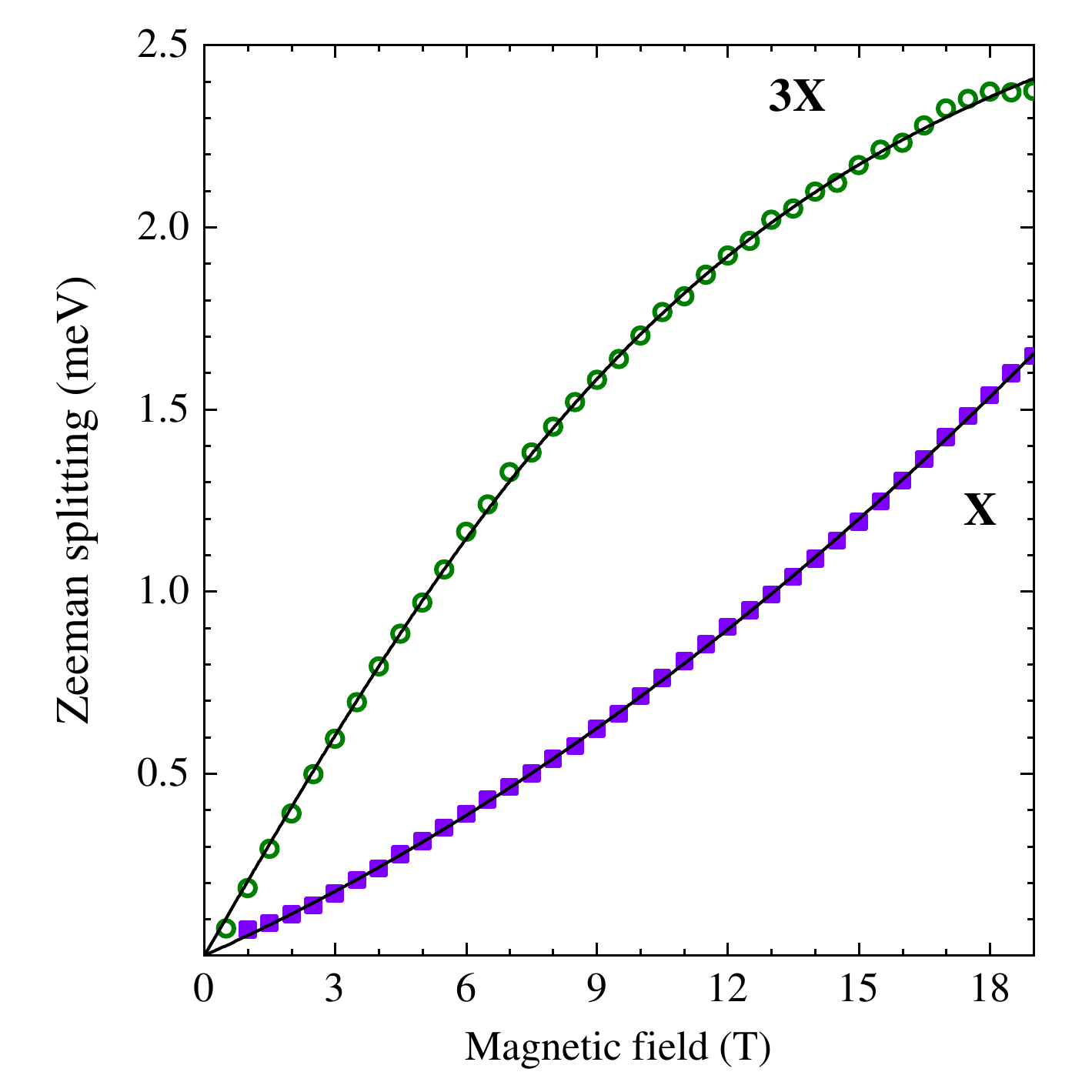}
    \caption{Magnetic-field dependence of the Zeeman splitting $\Delta E_{\mathrm{Z}} =|E_{\sigma^{+}}-E_{\sigma^{-}}|$ of the $\Xline$ (squares) and $\XXXline$ (circles) emission lines.
    The $\XXXline$ splitting is substantially larger than that of $\Xline$ and becomes strongly sublinear at high magnetic fields, whereas the $\Xline$ splitting exhibits a superlinear field dependence.
    The solid curves represent fits using Eqs.~(\ref{eq:ZeemanX}) and (\ref{eq:Zeeman3X}), respectively.
}
\label{fig:Zeeman}
\end{figure}

\subsection{Zeeman response}

We finally consider the Zeeman response of the two emission lines.
Figure~\ref{fig:Zeeman} shows the energy separation between the $\sigma^{+}$ and $\sigma^{-}$ components,
$ \Delta E_{\mathrm{Z}}(B) = \left| E_{\sigma^{+}}(B)-E_{\sigma^{-}}(B) \right|$, for the $\Xline$ and $\XXXline$ emission lines.
The zero-field fine-structure splitting is not explicitly included in the present analysis, as we focus on the field-induced splitting of
the circularly polarized emission components.
Both splittings increase with magnetic field, but their evolution is strikingly different.
The Zeeman splitting of $\Xline$ is relatively small and becomes progressively superlinear, whereas that of $\XXXline$ is approximately three times larger at low fields and exhibits a pronounced sublinear behavior at high magnetic fields.

In the low-field range, $B\lesssim8$~T, both data sets can be approximated by the conventional linear Zeeman relation
$\Delta E_{\mathrm{Z}} = |g_{\mathrm{eff}}|\mu_B B$, which yields effective Land\'e factors $|g_{\Xline}|\simeq1.12$ and
$|g_{\XXXline}|\simeq3.28$.
The considerably larger value for the $\XXXline$ line already indicates a strong shell dependence of the magnetic response.

For the $\Xline$ line, the upward curvature can be described by a magnetic-field-dependent effective $g$ factor.
Following the phenomenological form used for strongly nonlinear Zeeman splittings in semiconductor QDs~\cite{Jovanov2012}, we write 
\begin{equation}
g_{\Xline}(B) = g_{\Xline}^{(0)} + g_{\Xline}^{(1)}B ,
\label{eq:gX}
\end{equation}
which gives
\begin{equation}
\Delta E_{\mathrm{Z}}^{\Xline}(B) = \mu_B \left[ g_{\Xline}^{(0)}B + g_{\Xline}^{(1)}B^2 \right].
\label{eq:ZeemanX}
\end{equation}
A fit over the full magnetic-field range yields $g_{\Xline}^{(0)}=0.9255\pm0.0056$ and $g_{\Xline}^{(1)}=(0.03034\pm0.00037)$~T$^{-1}$.
The resulting root-mean-square deviation is only $5.4~\mu$eV.
This expression is used as an empirical parameterization of the measured field dependence rather than as a microscopic expansion of the
Zeeman Hamiltonian.

Such a nonlinear Zeeman response may arise from a magnetic-field-induced modification of the valence-band composition of the confined hole states.
Multiband calculations for III-V QDs have shown that magnetic-field-induced mixing of heavy-hole (HH) and light-hole (LH) components can produce a strongly field-dependent hole $g$ factor, while the corresponding electron
contribution is generally much less field dependent~\cite{Climente2005,Blokland2007,Jovanov2012}.
The superlinear behavior of the $\Xline$ splitting is therefore consistent with a progressive modification of the predominantly $s$-like hole state by HH-LH mixing.

The behavior of the $\XXXline$ line is qualitatively different.
Its Zeeman splitting becomes increasingly sublinear above approximately 10~T and tends toward a much weaker field dependence at the highest fields.
A simple quadratic correction of the form used for $\Xline$ does not reproduce this crossover satisfactorily.
We therefore describe the data using an effective field-dependent Land\'e factor
\begin{equation}
g_{\XXXline}(B) = \frac{g_{\XXXline}^{(0)}} {\sqrt{1+(B/B_s)^2}},
\label{eq:g3X}
\end{equation}
which leads to
\begin{equation}
\Delta E_{\mathrm{Z}}^{\XXXline}(B) = \frac{ \mu_B g_{\XXXline}^{(0)} B }{ \sqrt{1+(B/B_s)^2}}.
\label{eq:Zeeman3X}
\end{equation}
This expression preserves the conventional linear Zeeman response in the low-field limit, while accounting for a progressive reduction
of the effective $g$ factor with increasing magnetic field.
The parameter $B_s$ defines the characteristic field scale of this crossover.
The fit yields $g_{\XXXline}^{(0)}=3.552\pm0.014$ and $B_s=14.86\pm0.13$~T.
We note that the values of $g_{\Xline}^{(0)}$ and $g_{\XXXline}^{(0)}$ obtained from the full-field fits represent the extrapolated zero-field limits of the effective $g$ factors.
They therefore differ from the values extracted using a linear approximation over the finite field range $B\lesssim8$~T.

Equation~(\ref{eq:Zeeman3X}) should be regarded as an effective parameterization of the high-field crossover rather than as a microscopic model of
the valence-band spectrum.
The $3X\rightarrow2X$ transition involves a $p$-shell hole state, whose envelope orbital character differs from that of the ground $s$-shell hole and whose HH-LH admixture may therefore be substantially different.
Multiband calculations have shown that excited hole states in QDs can exhibit pronounced nonlinearities, level mixing, and anticrossings in magnetic field~\cite{Climente2005,Blokland2007}.
The observed reduction of the effective $g$ factor of the $\XXXline$ line is therefore consistent with a field-induced modification of the $p$-shell valence-band states.

\section{Discussion}

The central result of the present analysis is the separation between orbital and Zeeman responses of two emission lines from the same QD. 
The mean energies of the $\Xline$ and $\XXXline$ lines can be described using a common FD confinement energy and a common effective reduced mass, whereas their Zeeman splittings evolve in opposite nonlinear ways. 
Because both lines are recorded from the same dot under identical conditions, this comparison avoids dot-to-dot variations of size, composition, and strain that often obscure shell-dependent magnetic effects.

For the $\Xline$ line, the fitted low-field coefficient $\gamma_{\Xline}\simeq12~\mu$eV/T$^2$ is consistent with the conventional diamagnetic response of an $s$-shell exciton, while the gradual deviation from a pure $B^2$ dependence reflects the crossover toward the magnetic-confinement regime~\cite{Paskov2000,Babinski2006HighField}. 
The fitted value $\mu^\ast\simeq0.084m_0$ should be viewed as an effective parameter of the reduced excitonic FD model rather than as a direct bulk reduced mass. 
The measured quantities are optical transition energies of interacting few-particle configurations, so Coulomb correlations and valence-band mixing are implicitly folded into the fitted parameters~\cite{Korkusinski2009,Molas2016PRB,Mrowinski2019}.

The nonmonotonic dispersion of the $\XXXline$ emission provides a clear signature of the orbital degrees of freedom associated with
the $p$ shell.
Unlike the ground-state exciton, the triexciton involves several many-particle configurations that can be coupled through Coulomb interactions
and confinement anisotropy.
Within the effective two-level model introduced in Sec.~III.B, the observed nonmonotonic dispersion is reproduced by the lower-energy branch of
the coupled orbital configurations.
The fitted coupling strength, $|V_{\mathrm{mix}}|\approx5.7$~meV, introduces an additional characteristic energy scale alongside the lateral confinement energy. 
The interplay between these energy scales determines the low-field curvature and the position of the minimum of the $\XXXline$ transition energy, as described by Eq.~(\ref{eq:Bmin}).
Importantly, the effective splitting $\delta_p^{\mathrm{eff}}$ should not be identified with either a bare single-particle $p$-shell splitting or the fine-structure splitting of the optically active triexciton states.
A microscopic identification of the coupled configurations, their energies, and optical activities would require multiband configuration-interaction calculations for both the $3X$ and $2X$ states.

The Zeeman data provide an independent indication of a pronounced shell dependence of the hole states. 
At low fields, the $\XXXline$ splitting is approximately three times larger than the $\Xline$ splitting. 
Moreover, the $\Xline$ splitting develops a positive quadratic correction, whereas the $\XXXline$ splitting becomes sublinear. 
Multiband calculations and experiments on III-V QDs have established that HH-LH mixing can strongly modify both the magnitude and field dependence of hole $g$ factors~\cite{Climente2005,Blokland2007,Jovanov2012,Tholen2019,Moratis2021}. Recent work on GaAs QDs further demonstrates that magnetic response and hole $g$ tensors are highly sensitive to the symmetry and valence-band composition of the confined states~\cite{Schimpf2025}. 
Other multiband effects, including valence-band warping, can also contribute appreciably to hole $g$ factors in confined III-V structures~\cite{Trifonov2021}. 
We therefore regard HH-LH mixing as a physically motivated interpretation rather than a unique microscopic assignment.

The phenomenological form used for the $\XXXline$ Zeeman splitting should therefore not be interpreted as a microscopic HH-LH Hamiltonian. 
Its role is to quantify the experimentally observed crossover through the characteristic field $B_s$. 
A fully microscopic theory would require an explicit multiband hole Hamiltonian combined with configuration interaction for the relevant initial and final multiexciton states. 
The central experimental observation is therefore that the $\Xline$ and $\XXXline$ emission lines exhibit markedly different magnetic responses,
despite their orbital dispersions being reproduced within a common effective confinement model.

\section{Conclusions}

We have compared the high-field orbital and Zeeman responses of the $\Xline$ and $\XXXline$ emission lines from a single GaAlAs/AlAs QD.
The $\Xline$ line, originating from the $X\rightarrow0$ recombination within the $s$ shell, shows a positive orbital shift that gradually deviates from the low-field quadratic regime.
In contrast, the $\XXXline$ line, originating from the $3X\rightarrow2X$ recombination involving the $p$ shell, exhibits a nonmonotonic dispersion with a minimum near 14~T.

A simultaneous analysis within a modified FD framework reproduces both dispersions using common values of $\hbar\omega_0$ and $\mu^\ast$, together with an effective coupling between $p$-shell triexciton configurations. 
Within this model, the nonmonotonic dispersion of the $\XXXline$ emission reflects the competition between magnetic confinement and
the orbital response of the coupled configurations.

The Zeeman response is strongly shell dependent.
At low fields, the $\XXXline$ splitting is approximately three times larger than that of $\Xline$.
With increasing magnetic field, the $\Xline$ splitting becomes superlinear, whereas the $\XXXline$ splitting becomes sublinear.
These opposite trends are consistent with different magnetic-field-induced modifications of the valence-band states associated with the $s$ and $p$ shells.

Taken together, the results demonstrate that excited-shell multiexciton emission provides a sensitive probe of orbital configuration mixing and shell-dependent Zeeman responses in semiconductor quantum dots.

\section{Acknowledgments}
M.R.M. acknowledges support from the National Science Centre, Poland (Decisions No. DEC-2013/08/T/ST3/00665 and No. DEC-2013/09/N/ST3/04237) during his Ph.D. studies. 
The publication was created as part of a project co-financed by the Polish Ministry of Science and Higher Education under Contract No. 2025/WK/01. 
We acknowledge the support of LNCMI-CNRS, a member of the European Magnetic Field Laboratory (EMFL).

\bibliographystyle{apsrev4-2}
\bibliography{biblio}

\end{document}